# Ultrafast Polaron Formation Efficiently Traps Electrons Beneath the Rutile $TiO_2(110)$ Surface

*Xiang Zhang, Lukas Gierster*, and Julia Stähler*

Humboldt-Universität zu Berlin, Institut für Chemie, 12489, Berlin, Germany

*corresponding author, lukas.gierster@hu-berlin.de

**Abstract**

Rutile $TiO_2$ is important for transparent optoelectronics as well as light harvesting and has favorable band edge positions for many photocatalytic reactions. It is widely assumed that optical excitation leads to quasi-free electrons in the conduction band that eventually take part in charge or energy transfer processes once energy level alignment allows. While electron trapping in polaron states was mentioned as a possible source of the intrinsically low diffusivity, it has not gained much attention in discussing electron transfer processes. Here, using femtosecond time-resolved photoelectron spectroscopy on the rutile $TiO_2(110)$ surface, all elementary steps of electron relaxation after photoexcitation are resolved. Contrary to widespread assumptions, only a minority of electrons is present as quasi-free carriers in the conduction band at the Brillouin-zone center. The majority is trapped within only 17 fs below the conduction band, with a remarkably large binding energy of 0.3 eV below the Fermi energy and in the subsurface/bulk of the sample. The fast-trapping time, strong binding energy and subsurface/bulk localization of electron polarons strongly limit the electron transfer capability and reactivity. This finding is therefore fundamental for the future development of applications based on rutile $TiO_2$.

# 1. Introduction

Rutile $TiO_2$ is one of the most studied semiconductors for photocatalysis and transparent electronics. This is particularly true for crystals exhibiting the thermodynamically most stable (110) orientation, which dominates the surface morphology in rutile nanostructures[1]. As pristine $TiO_2$ often does exhibit limited performance on its own, applications exploit synergistic effects to enhance its functionality. For example, the photocatalytic activity of $TiO_2$ can be increased with addition of noble metal particles exploiting plasmonics and mixing of rutile and anatase phases[2,3]. The development of models to explain its functionality typically relies on the position of the band edges, which is measured using stationary methods, such as ultraviolet photoelectron spectroscopy[4], electrochemical measurements (Mott-Schottky analysis)[3], inverse photoelectron spectroscopy[5] and pure optical measurements[6]. These approaches rely on the assumption that the electrons are present as quasi-free charge carriers at the conduction band (CB) minimum to begin with. Besides energy level alignment considerations, the reactivity of electrons is also believed to be strongly dependent on extrinsic causes, such as trap states due to defects, adsorbate-induced states, surface band-bending and alike[7–10]. Alternatively, the intrinsically low exciton diffusivity of rutile $TiO_2$ is held responsible for its low performance compared to e.g. anatase $TiO_2$[11]. In how far polaron formation contributes to this, beyond effective mass effects and scattering of quasi-free carriers in the band structure, is rarely explored. Possible reason is the complicated experimental access to these quasiparticles.

A technique ideally suited to investigate ultrafast electron dynamics is time-resolved photoelectron spectroscopy (tr-PES), as it measures electron energies of photoexcited electrons with respect to the Fermi energy. For rutile $TiO_2$, tr-PES has revealed that photoexcited electrons in the $TiO_2$ CB exhibit femtosecond energy relaxation times towards the CB minimum[12,13]. It was shown that electrons can also be photoexcited into the CB from defect states, which opens photoexcitation pathways with photon energies below the fundamental band gap[12,14]. Furthermore, the technique was applied to measure the charge injection from dyes into the CB[15] as well as the charge injection into adsorbates[16] from direct interfacial photoexcitation. Beyond tr-PES, time-resolved optical spectroscopy, which can only provide relative energy differences, is widely used in $TiO_2$ research. Much effort was devoted to understanding nanoscale synthesized $TiO_2$. For example, while electron-hole recombination timescales of single crystal $TiO_2$ samples are in the range of picoseconds to nanoseconds[17–19], defect and surface space charge layer-mediated trapping can prolong the lifetime to microseconds and longer[20], which is potentially crucial for charge transfer reactions [21]. Such trapping processes are promoted in nanostructured $TiO_2$: Many studies provide evidence that electrons in $TiO_2$ nanoparticles as well as nanorods are trapped at defects or surfaces on a femtosecond to picosecond timescale[7–10,22,23]. Further research areas directly address charge transfer dynamics across interfaces[24], and more recently, time-resolved spectroscopy of *in-operando* systems[25].

Beyond the studies mentioned above, femtosecond time-resolved investigations of the *intrinsic* electron dynamics in rutile $TiO_2$ after excitation across the fundamental band gap (first dipole allowed optical transition at 3.6 eV[26]) is still missing. As for any semiconductor photoexcitation of rutile $TiO_2$ across the band gap will lead to relaxation dynamics that, generally, could encompass the many-body effects displayed in **Figure 1**. These effects would, if observed, all result from intrinsic sample properties and could occur in a defect-free sample: (a) In a semiconductor, quite commonly, bound electron-hole pairs (excitons) are formed upon photoexcitation (**Figure 1a**). The Coulomb potential of the photohole provides bound states for the photoelectron, effectively lowering its energy compared to quasi-free conduction band carriers[27,28]. (b) Beyond exciton formation, the equilibrium band structure can be changed by band gap renormalization under high excitation fluence conditions. This shifts VB and CB closer together due to an increase of the screening of the Coulomb interaction (**Figure 1b**). (c) Further, the surface photovoltage effect is common in semiconductors and occurs due to a space charge region at the surface. This leads to spatial separation of electrons and holes (process 1 in **Figure 1c**) and thereby modifies the potential and the band edges at the surface after photoexcitation (process 2). (d) Lastly, excited carriers in semiconductors can form polarons. This happens when the crystal lattice deforms (**Figure 1d**) to energetically stabilize and localize a charge carrier. It is nowadays widely agreed that excess electrons provided by *defects* form polarons in rutile $TiO_2$[29–31]. Defects such as oxygen vacancies and Ti interstitials typically lead to n-type doping in $TiO_2$[1] with the CB very close to $E_F$[5]. Photoelectron spectroscopy and scanning tunneling spectroscopy can provide the electronic energy or vertical ionization energy $E_{vert}$ of the polaron, which is its binding energy with respect to the CB minimum (cf. **Figure 1d)**. Calculation of the polaron formation or adiabatic binding energy $E_{ad}$ requires taking into account the lattice reorganization energy $\lambda$, i.e. $E_{vert} = E_{ad} + \lambda$ [32]. The calculated high $E_{vert}$ (0.7-1.3 eV) of defect-induced polarons leads to a band gap state at around 0.7 eV below $E_F$ in thermodynamic equilibrium[32–35].

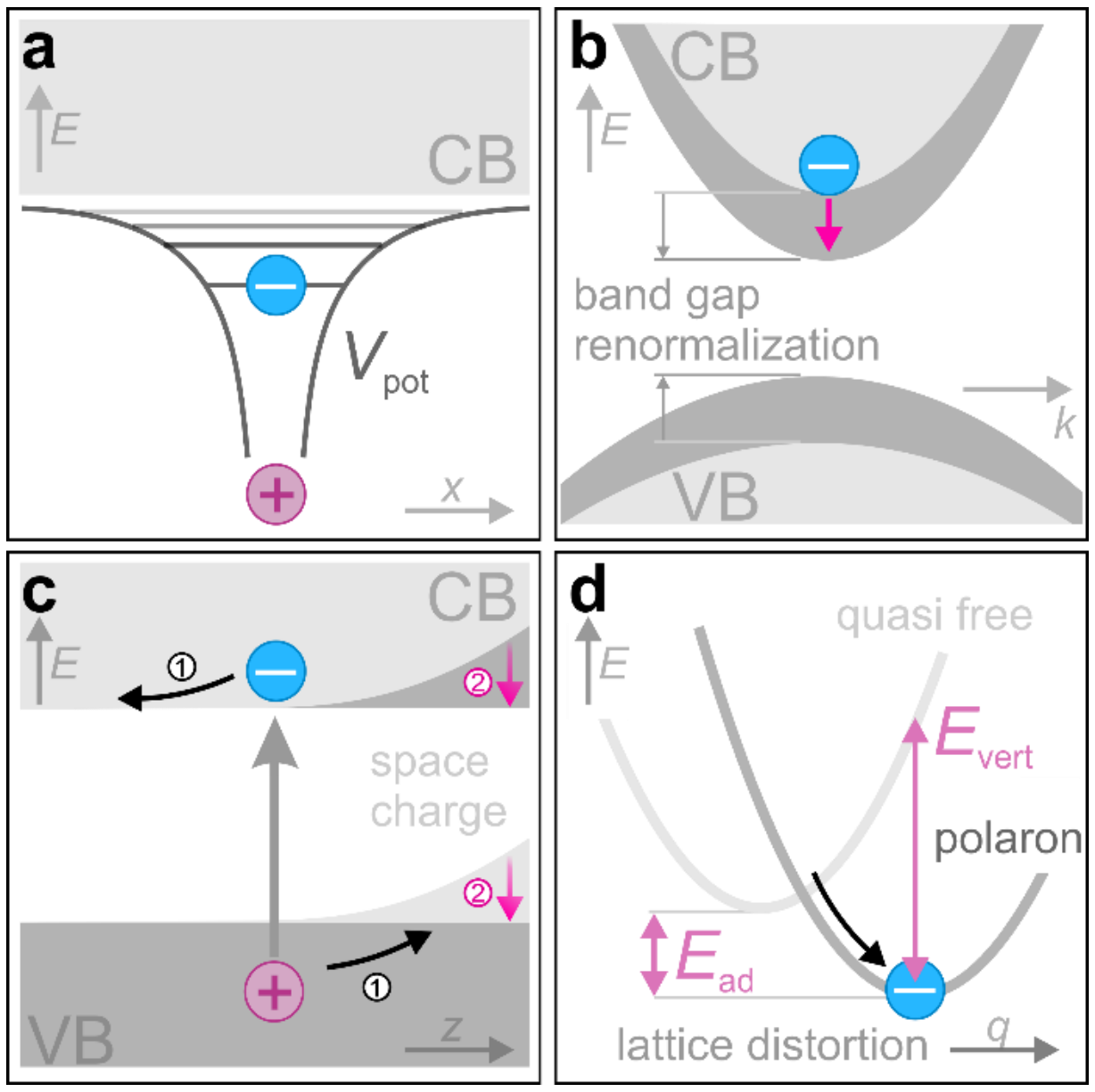

**Figure** 1 Four different many-body effects after photoexcitation of a semiconductor. a) Exciton formation, b) band gap renormalization, c) surface photovoltage, d) polaron formation.

For *photoexcited* electrons, a notable number of theoretical studies[29,35–41] in recent years have predicted electron polaron formation in rutile $TiO_2$. Time-resolved simulations come to the result of an ultrafast 25 fs polaron formation in a perfect lattice[40,42], with somewhat lower binding energies as for defect-doped $TiO_2$[33]. $E_{ad}$ and $E_{vert}$ vary between 0.1 to 0.19 eV and 0.5 to 1 eV, respectively, depending on the calculation method[36,42,43]. These are high values that are very relevant for energy level alignment and electron transfer considerations. $E_{ad}$ lowers the driving force of electron polarons to transfer to an adjacent material relative to conduction band electrons. Furthermore, electron transfer becomes thermally activated, with a barrier depending on both the adiabatic binding energy and structural reorganization energy[44]. Electron polaron formation in rutile might therefore explain several photocatalytic findings, for example the reduced efficiency in H production upon water splitting compared to anatase polymorphs[45,46].

As described in a recent review[47], the presence of photo-generated electron polarons in rutile $TiO_2$ has been explored with stationary experimental methods using THz conductivity measurements[48], electron paramagnetic resonance spectroscopy[49] as well as IR spectroscopy of photoexcited $TiO_2$(110)[46,50] and $TiO_2$ nanoparticles[51]. Furthermore, optical spectra of photoexcited $TiO_2$ nanoparticles resemble those of chemically doped rutile crystals[52]. Time-resolved measurements also *indirectly* indicate that polaron formation occurs on an ultrafast timescale, generating coherent phonons following rapid charge injection from a photosensitizer molecule[24]. For anatase $TiO_2$, time-resolved X-ray absorption with structural and chemical state sensitivity were employed to detect polaron formation dynamics[53,54], but not so for rutile $TiO_2$.

What are the properties of the electron polaron, i.e. the formation time, its electronic energy? Would electrons be preferentially trapped at the surface of rutile $TiO_2$ or rather in the subsurface/bulk, which they do in case of defect-induced electron polarons[31], but also in case of photoexcitation according to theoretical calculations[35,42]? Perhaps most importantly, how many electrons are actually present as quasi-free electrons and how many become trapped as polarons?

Here, we apply tr-PES to a rutile, n-type doped $TiO_2$(110) single crystal after photoexcitation across the direct band gap ($h\nu = 4.1$ eV). We show that only a minor fraction of the photoexcited electrons remains quasi-free at the Brillouin zone center (hot electrons in the CB). The majority of electrons are trapped with a time constant of 17 fs below the conduction band minimum, at a binding energy of 0.3 eV below the Fermi energy. These electrons stabilize further in energy on a time scale of 133 fs and have a lifetime longer than 300 ps. Remarkably, variation of the surface oxygen vacancy concentration and hence the surface band bending leaves the signal unaffected, which means that the electrons are actually trapped *underneath* the surface band bending region in the subsurface/bulk. The fast formation time, high binding energy, the dynamical energy stabilization and subsurface/bulk localization are consistent with theoretical predictions of polaron formation in a perfect lattice, with the measured binding energy of 0.3 eV as the lower bound of the vertical ionization energy $E_{vert}$. This study provides the first comprehensive and combined time-, energy- and depth- dependent measurement of electrons photoexcited across the direct band gap of rutile $TiO_2$ and shows that the majority is trapped very quickly at low energies. We conclude that polaron formation is an elementary property of rutile $TiO_2$ and provides a non-equilibrium correction of the electronic energy of photoexcited electrons in the CB. Low energy and subsurface localization both reduce the likelihood of adsorbate reduction and of charge transfer across heterointerfaces, which needs to be considered to understand and optimize $TiO_2$ applications.

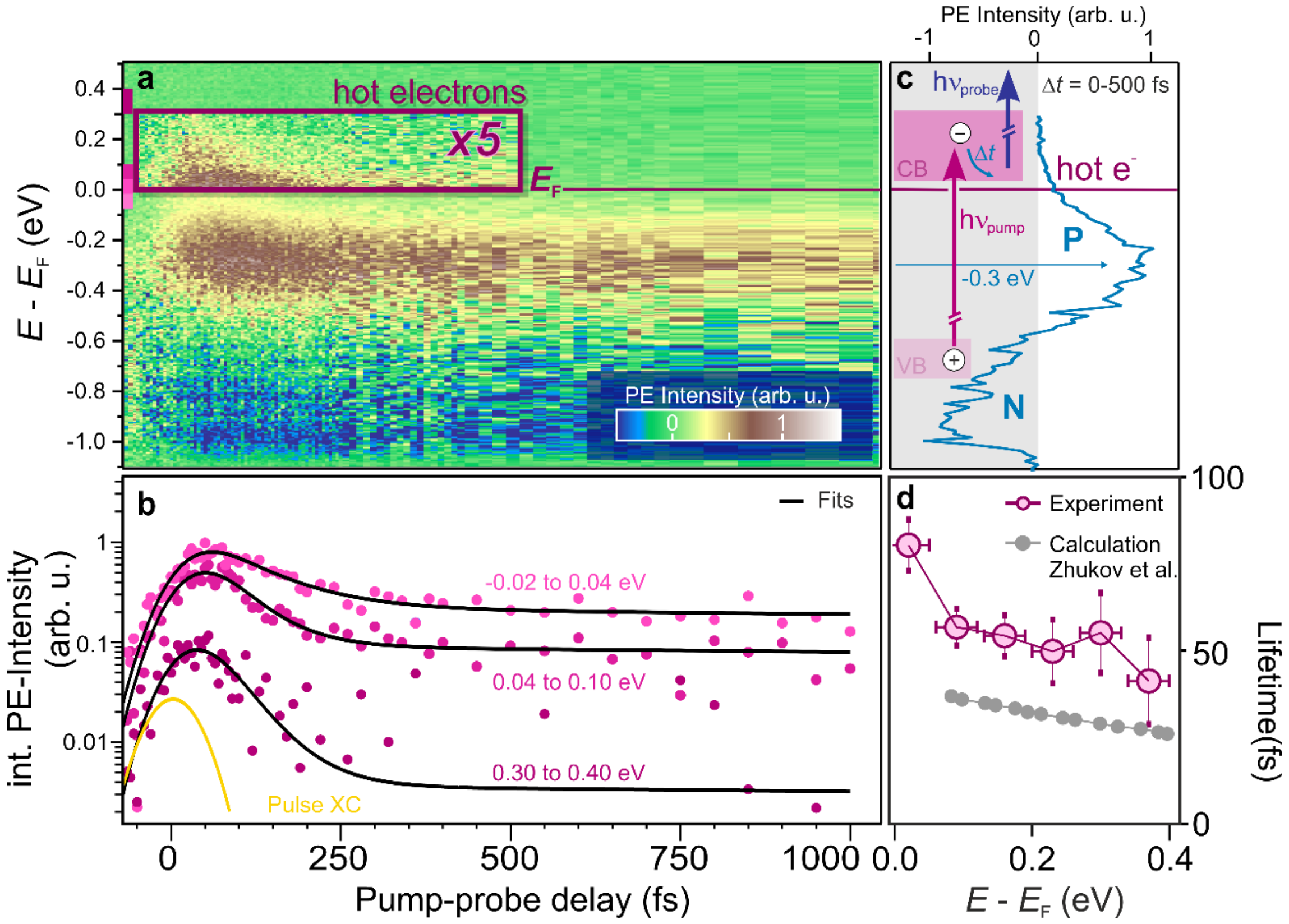

**Figure 2** (a) False color plot of the time-resolved photoelectron intensity after subtracting the stationary background taken at negative delays. Inset: The region close to time zero and adjacent to the Fermi level is magnified by a factor of 5 to highlight the hot electron dynamics. (b) Integrated intensity transients of the pump-induced hot electron population above the Fermi level. The integration windows are illustrated as colored boxes in the false color plot in (a). Black curves: Fits using equation (1). (c) Photoelectron spectrum averaged between 0–500 fs and energy level scheme for illustration. (d) Comparison of the hot electron lifetime from our experiments and a theoretical prediction[55].

## 2. Results

### 2.1. Electron populations above and below $E_F$

The $TiO_2(110)$ sample is prepared as described in the experimental section and the surface quality confirmed by low energy electron diffraction, measuring the work function and the stationary photoelectron distribution that agree with literature. In particular, a band gap state at 0.6-0.7 eV below the Fermi energy is present in the stationary photoelectron distribution as in previous studies (section 1 of the Supplementary Information). In tr-PES, the sample is photoexcited with ultrashort UV pump laser pulses and the induced change of the electron distribution monitored with probe laser pulses of $h\nu = 6.2$ eV by photoelectron spectroscopy. Femtosecond time resolution is achieved by varying the time delay between pump and probe laser pulses (cf. energy scheme in Fig. 2c). The probe photon energy is larger than the work function $\Phi$ of the sample and allows to access the pump-induced electron dynamics around $E_F$. A representative tr-PES dataset using across band gap photoexcitation ($h\nu_{pump}$ = 4.1 eV) is shown in **Figure 2a**. The pump-induced photoelectron intensity change is shown in false colors versus pump-probe delay and energy. A small signal due to photoexcited electrons is observed *above* $E_F$ (magnified by ×5 in the inset), which is attributed to electrons with excess energy in the CB. The most prominent signal is, however, detected *below* $E_F$ and will be discussed further below after evaluating the hot electron lifetimes *above* $E_F$.

**Figure 2b** shows integrated intensity transients at various energies above $E_F$. The intensity of the photoelectron signal becomes higher for lower excess energies, and the lifetimes become visibly longer. Close to $E_F$ (green and black trace) the signal does not decay entirely within the delay window of 1 ps. The curves are fitted with the sum of two exponential decays convolved with the laser cross correlation $f(t)$:

$$I(t) = (Ae^{\frac{-t}{\tau_{\text{hot}}}} + Be^{\frac{-t}{\tau_{\text{CB}}}}) \otimes f(t) \qquad (1)$$

The first exponential with $\tau_{hot}$ describes the apparent energy relaxation of the hot electrons. The second exponential accounts for the long-lived signal that is attributed to the electrons at the CB minimum. Their lifetime $\tau_{hot}$ cannot be determined and is fixed to large value of 10 ns. $f(t)$ is modelled with a Gaussian function. Time zero and cross correlation width are globally optimized for all transients. The fits describe the data well. The electron relaxation times $\tau_{hot}$ are shown in **Figure 2d** as a function of energy. They rise from 40 fs at 0.4 eV excess energy to about 80 fs at $E_F$. This is in agreement with previous measurements by Thornton and coworkers, which report the decay of a hot electron signal with 70 fs at $E_F$.[12] Considerably shorter lifetimes at higher excess energies are also consistent with coherent two-photon photoemission by Petek and coworkers at $TiO_2(110)$.[13] Relaxation times as a function of excess energy have not yet been published, to our knowledge. The theoretical predicted electron relaxation times by Zhukov *et al.* are given as comparison in the same graph[55,56]. They are somewhat shorter than those experimentally determined, but follow the same trend. Theory attributes the fast energy relaxation times to the strong electron-phonon interaction in $TiO_2$.[55,56]

Besides the small signal of hot electrons *above* the Fermi level, the most prominent features lie below $E_F$, build up after time zero and live for longer than 1 ps. The energetic position and shape of these features can be evaluated by inspecting a spectrum at a specific delay. The blue curve in **Figure 2c** displays the averaged pump-induced photoelectron intensity between 0-500 fs. P is centered at -0.3 eV below $E_F$, and has a width of several hundred meV. Another feature, N, lies at lower energies and is terminated by the low energy cut-off of the photoelectron spectrum. Note that N varies for different data sets and surface conditions, while the magnitude and dynamics of P are literally identical (section 3 of the Supplementary information). This demonstrates that P and N are not due to the same origin. Generally, negative signals like N result from positive signals in the subtracted background spectra, for example defect states that are being depleted by the pump-laser pulse in the time-resolved spectra.

An important question is how the photoexcited electrons are distributed between P and the quasi-free hot-electron population above the Fermi energy. We therefore compare the integrated photoelectron intensities associated with the two signals. Integration of the PE intensity of P from -0.6 eV to 0 eV, and the hot-electron signal from 0 to 0.6 eV yields maximum intensities of $N_P$ = 61 arb. u. and $N_{hot}$ = 8 arb. u., respectively (transients shown in section 4 of the Supplementary Information). The P signal is therefore a factor 7.6 of larger than the hot-electron signal. Assuming comparable photoemission matrix elements for the two states as discussed in the Supplementary Information, the corresponding fraction of photoexcited electrons ultimately populating the P state is $f_P = N_P / (N_{hot} + N_P) \approx 88\ \%$.

Thus, the integrated photoelectron intensities indicate that the majority of the detected pump-induced electrons reside in P rather than in the quasi-free hot-electron population. The photoelectron signal arises from electrons at the Brillouin zone center ($\Gamma$ Point) in our experimental setup (cf. experimental section). These electrons can be considered as the most relevant for electron transfer processes to molecules across interfaces, as other electrons have to dissipate momentum to transfer into molecular orbitals.

It is important to stress that the photoinduced, additional photoelectron intensity of P is observed *below* the equilibrium Fermi level. In contrast to a pump-induced population of normally unoccupied states of the equilibrium band structure, such as the $TiO_2$ CB, all electronic states are $E_F$ at 0 K. And even at 100 K as in the present experiment, the Fermi distribution is smeared out by only few to tens of meV. Thus, photoexcitation cannot populate states lying several hundred meV below $E_F$, unless they were *generated* by photoexcitation. The latter can occur by the various processes mentioned in the introduction: many-body effects like exciton or polaron formation can lower the binding energy and create additional states even below $E_F$.[57] In addition, a transient lowering of the CB due to photoinduced band gap renormalization or surface photovoltage may also cause positive signals below $E_F$. This will be discussed in detail below after a further characterization of P that aids in disciminating the different effects.

## 2.2. Excitation pathway of P

Photoexcitation can either occur *across* the band gap or from occupied defect states *within* the band gap to the conduction band minimum,[28,58] or even from occupied to unoccupied defect states particularly at surfaces[13,14]. If P resulted from the first optically allowed transition in $TiO_2$, we would expect that its action spectrum would follow the optical absorption spectrum of low defect, single crystal rutile $TiO_2$.

**Figure 3** shows the photoelectron intensity of P as a function of pump photon energy (normalized by pump and probe laser fluence and averaged from 30-150 fs). The lowest photon energy at which P can be detected is 3.71 eV. The intensity then steeply rises to a maximum around 4.0 eV. Comparison of the action spectrum to experimental optical absorption spectra of $TiO_2(110)$ from various groups (solid lines) shows reasonably good agreement. Further, optical absorption calculations for a perfect lattice without defects[26] and without considering momentum-indirect optical transitions leads to a similar threshold of 3.6 eV. We therefore conclude that the observed threshold for P formation corresponds to photoexcitation across the direct band gap of a (sufficiently) defect-free sample. This means that P originates from CB electrons that undergo additional stabilization due to many body effects as illustrated by **Figure 1**.

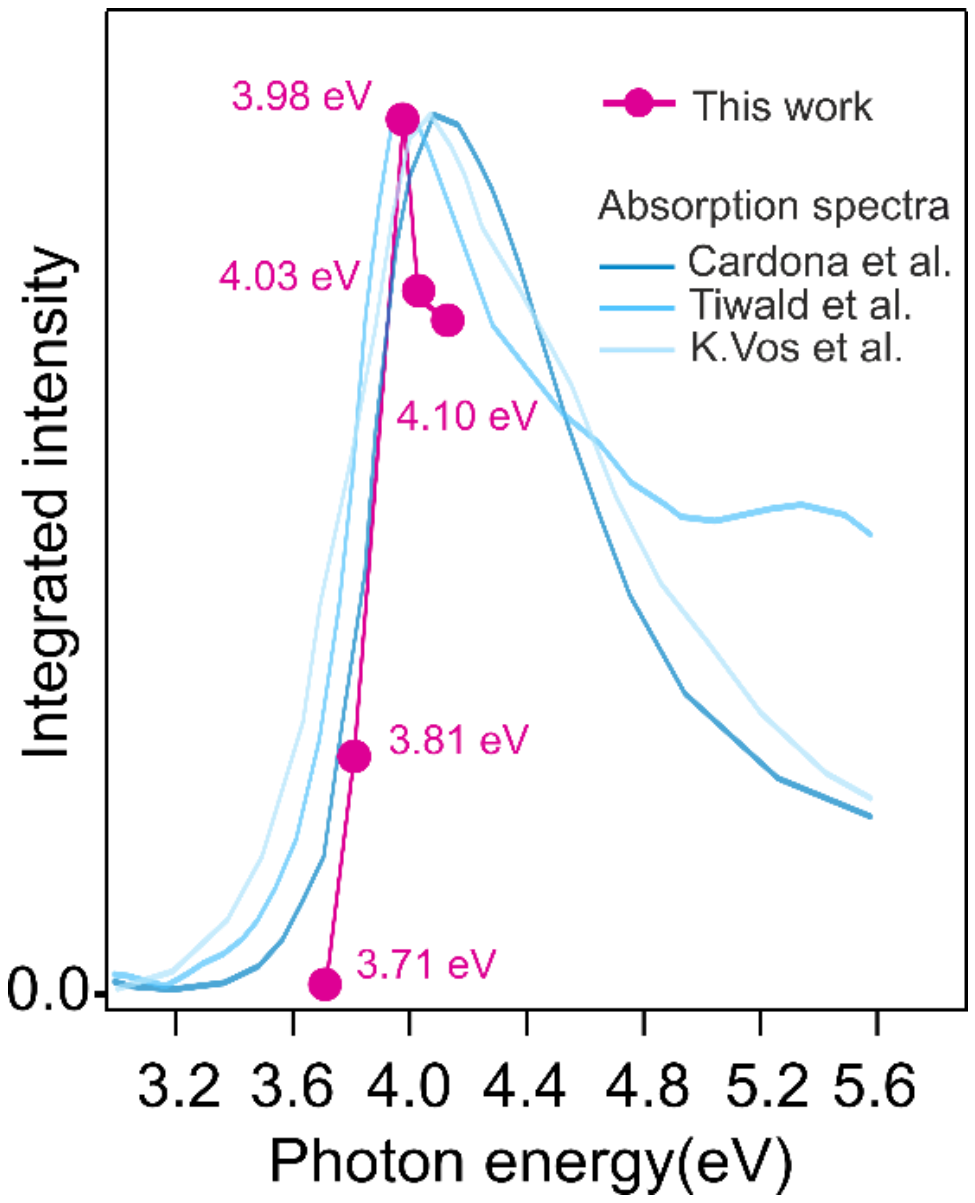

**Figure 3** Action spectrum of P below $E_F$ using different pump laser photon energies. $h\nu_{probe}$: 6.2 eV. UV-Vis absorption data from different groups (Cardona et al.[59], K.Vos et al.[60] and Tiwald et al.[61]) are included for comparison.

## 2.3. Effect of surface conditions on P

The pump-induced electronic population that is detectable by photoemission must be resulting from the near-surface region of the $TiO_2$ sample due to the finite mean free path of electrons in condensed matter. These are the electrons that potentially contribute to surface photochemistry. As the majority of them are cumulating in the P signal, it seems important to determine whether it is a surface specific feature or a bulk phenomenon. To do so, we prepare a sample surface with low and one with high surface oxygen vacancy concentration (sample $S_{low}$, sample $S_{high}$). The oxygen vacancy concentration is controlled with oxygen annealing in ultrahigh vacuum, as described in the experimental section. Sample $S_{low}$ exhibits almost flat band conditions. In contrast, the larger number of oxygen vacancies of $S_{high}$ changes the doping of the surface, i.e. induces excess carriers and thereby modifies the surface potential and induces downward band bending. This is evidenced by the measurement of surface photovoltage shifts (section 2 of the Supplementary Information), which are almost completely absent for sample $S_{low}$, but prominent for sample $S_{high}$. At the same time, the work function decreases from 5.1 eV ($S_{low}$) to 4.9 eV ($S_{high}$). Based on these strongly differing surface potentials, a significant modification of P would be expected if it were a surface state.

**Figure 4** shows spectra of P for the two sample surfaces. Clearly, the peak positions for $S_{low}$ and $S_{high}$ literally coincide. The here shown spectra are normalized. More spectra for sample surfaces with various work functions are shown in the Supplemental Information section 3. These spectra are recorded under identical excitation condition, and suggest that even the magnitude of P is the same. This demonstrates that P is independent of the oxygen vacancy-induced changes of the surface potential. In other words, P cannot be a surface feature, but must be originating from below the surface space charge region. Note that downward band bending at the $TiO_2$ surface is constrained to a few atomic layers (i.e. 1-2 nm), based on theory[62–64], which is also consistent with the surface sensitivity of photoelectron spectroscopy (electron mean free path of a few nm[65,66] for the low electron kinetic energies in the present experiments).

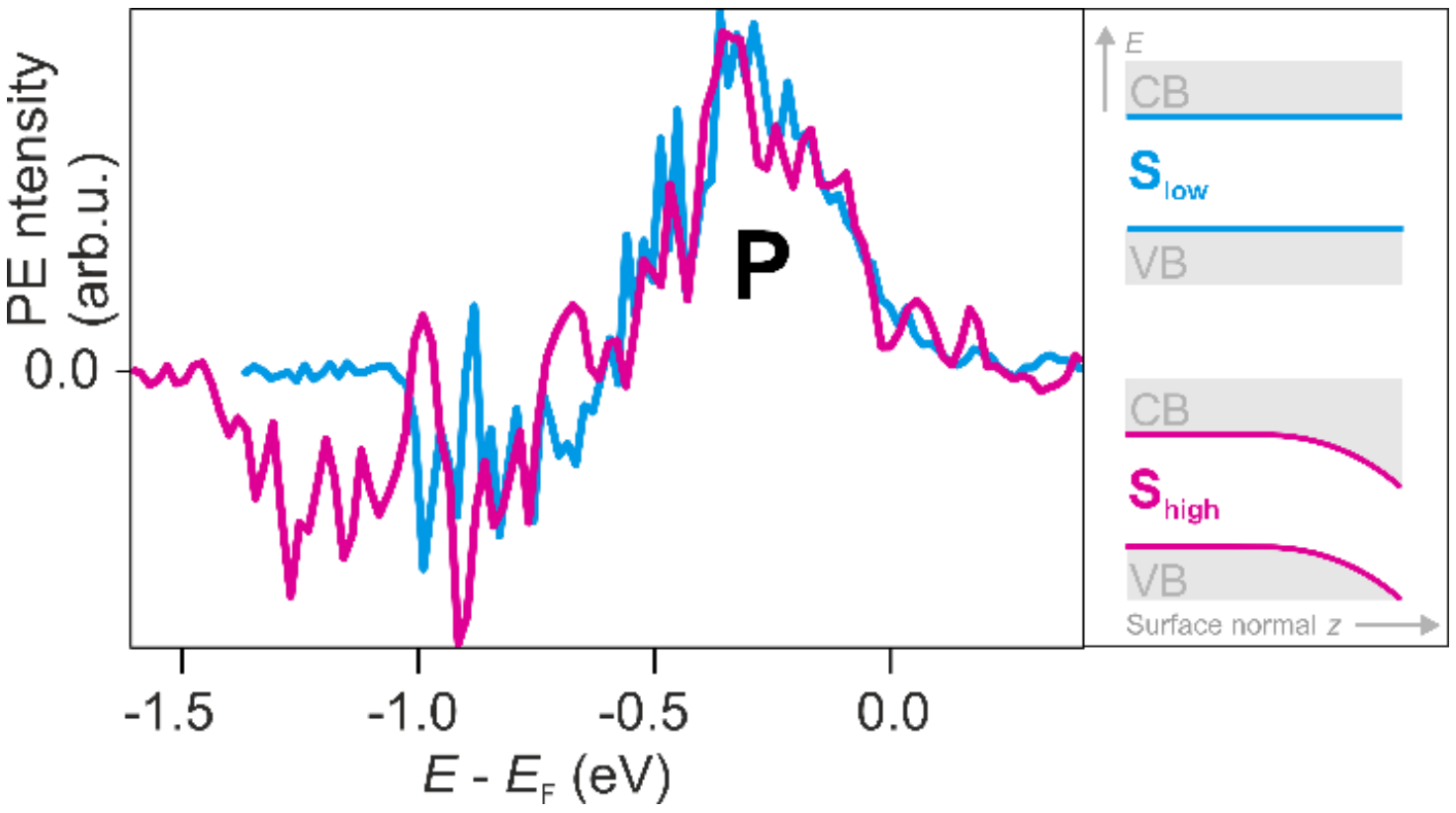

**Figure 4**. Pump-induced photoelectron intensity of P, averaged from 150-900 fs for two samples with different oxygen vacancy surface concentrations and different surface potential, normalized at their peak maximum. Sample $S_{low}$ exhibits almost flat band conditions, while sample $S_{high}$ exhibits downward band bending. The independence of P of the band bending indicates that it originates from below the surface space charge region (see text).

## 2.4. Origin and dynamics of P

The above characterization has shown that P is resulting from electrons photoexcited to the CB and is a signal originating from below the surface space charge region. As mentioned in section 2.1, P cannot be due to the electrons populating parts of the equilibrium electronic band structure because it is detected *below* $E_F$. The electrons must have experienced energetic stabilization, which can happen either due to exciton formation (a), band gap renormalization (b), surface photovoltage (c), or polaron formation (d) as described by Fig. 1.

We first consider (a) exciton formation. There are different species of excitons in semiconductors:

i) Free excitons

ii) Excitons bound by Coulomb interaction to a charged defect (defect-bound excitons)

iii) Excitons trapped in the surface space charge region: Surface band bending causes localization of electron or hole at the surface leading to “surface excitons”[21,57].

iv) Deep defects can be directly photoexcited, leading to “defect excitons” with the hole or electron as part of the exciton in a defect level[67,68].

v) Self-trapped excitons: A free exciton deforms the lattice and gets trapped, i.e. polaron formation of electrons or holes, or both with, in addition, Coulomb binding between electron and hole[69].

If one of these cases applies, it has to account for the high binding energy of 0.3 eV of P. The high static permeability of $TiO_2$ leads to a weak Coulomb interaction (exciton binding energy only 4 meV[70,71]). Therefore i) and ii) can be excluded. In cases iii) and iv) the binding energy of excitons can be significantly enhanced, as electrons or holes are strongly localized at the interface or by direct photoexcitation of defects[57,67,69,72]. However, we have shown above that P is a bulk signal and that defects are not directly involved in the photoexcitation process. This excludes scenario iii) and iv), leaving only case v), which involves a polaronic contribution to the exciton binding energy. In other words, if P has an excitonic character, it is stabilized by polaron formation of the electrons and/or holes. We will come back to this scenario at the end of the section.

The second possibility (b), band gap renormalization, would be characterized by a transiently occupied conduction band, which is shifted down in energy due to the photoinduced shrinkage of the band gap, thereby resulting in the signal P. Such effect is observed in semiconductors at high laser fluence in the $mJ/cm^2$ range and increases as the laser fluence increases[73]. Due to the large dielectric permittivity of $TiO_2$, band gap renormalization should be small and on the order of few to tens of meV[74]. If band gap renormalization was at the origin of P, we would expect that the conduction band minimum, i.e. P, shifts further down in energy as we increase the fluence. To test this, we vary the pump laser fluence between 0.4 and 1 $mJ/cm^2$ and inspect the changes of P. The resulting photoelectron spectra, averaged over 150-200 fs and normalized by pump laser fluence, are shown in **Figure** . Clearly, P remains at -0.3 eV for all pump laser fluences. Therefore, we can rule out the band gap renormalization scenario as the origin of P.

In the third scenario (c), surface photovoltage would need to create a similar photoinduced downward shift of the CB minimum below the Fermi energy as discussed for band gap renormalization in order to account for the spectral signature of P. A photoinduced downward shift due to surface photovoltage would require an equilibrium *upward* surface band bending as illustrated in Figure 1c. Photoexcitation would be followed by charge separation (process 1) and a subsequent downward shift of the surface bands (process 2). As discussed in section 2 of the Supplemental Information, we actually observe a surface photovoltage effect on long time scales of tens of picoseconds, but exclusively for sample $S_{high}$ with a large surface defect density. In that case, the direction of the SPV indicates that the bands are bent *downwards* at the surface in equilibrium. Moreover, as P is independent of the surface defect density (cf. **Figure 4**), it is clearly independent of the surface photovoltage effect.

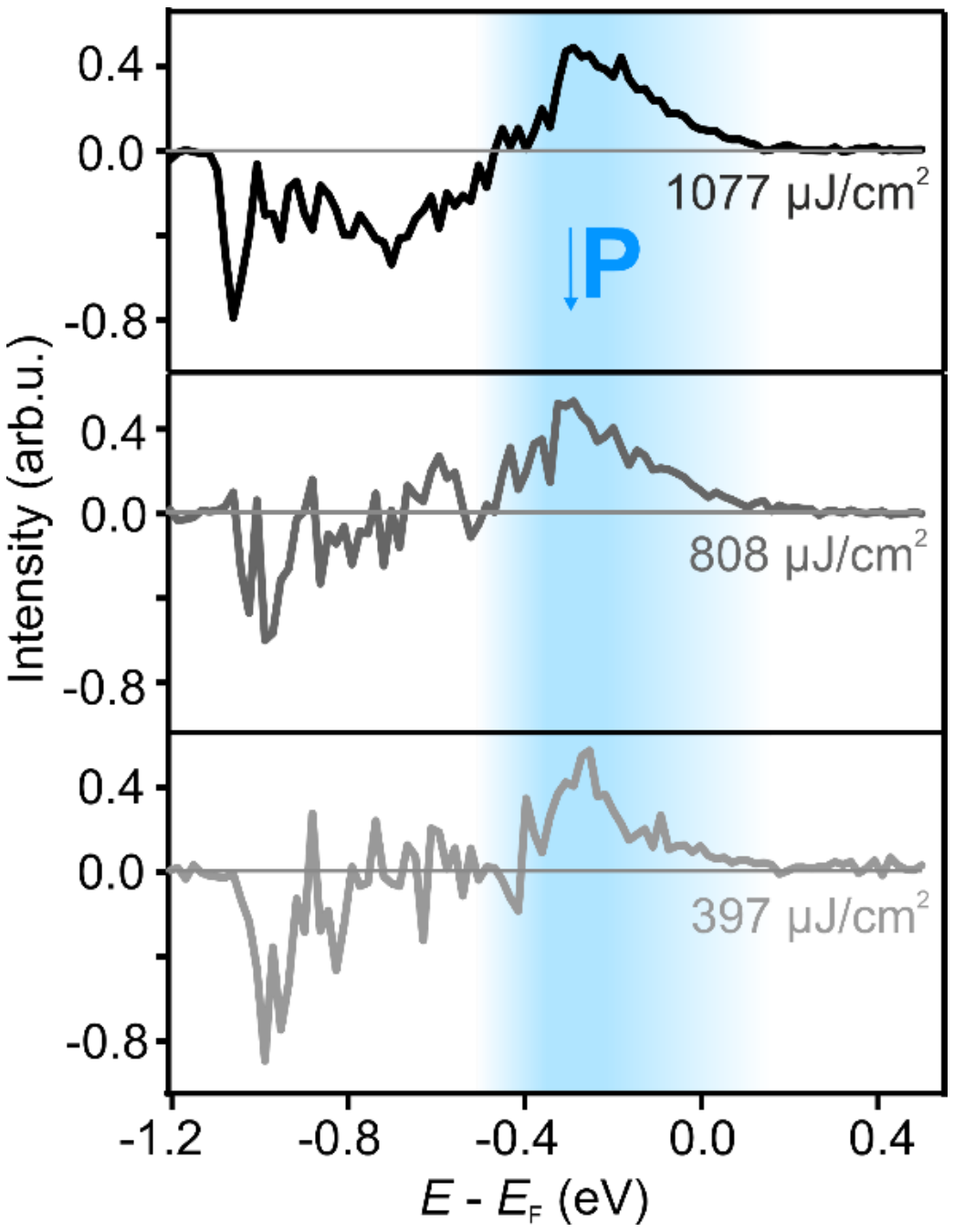

**Figure 5**. Pump-induced photoelectron intensity, averaged between 150-200 fs using different pump laser fluences and same probe laser fluence. The spectra are normalized by pump laser fluence.

Based on the above exclusions, we can conclude that P has polaronic character. As outlined in the introduction, polarons in $TiO_2$ are theoretically predicted to have i) a large vertical binding energy of 0.5-1 eV[36,42,43], which defines their detected energy with respect to the CBM in a PES experiment. Furthermore, they ii) exhibit subsurface rather than the surface localization at $TiO_2(110)$ and can also be formed in the $TiO_2$ bulk[42], iii) have a fast formation time of 25 fs and, iv) exhibit energy stabilization in time[42]. The high binding energy of P (0.3 eV below $E_F$) is in agreement with prediction i) and, as shown above, P is independent on the variation of the surface potential (cf. **Figure 5**) and must originate from below the surface space charge region in agreement with prediction ii. Next, we determine the formation time of P (prediction iii).

**Figure a** shows the integrated intensity of P as a function of pump-probe delay. The signal rises on a timescale comparable to the cross correlation, partially decays, and retains a substantial fraction of its intensity beyond 1 ps. To extract the rise time, we use the population model

$$g(t) = (1 - e^{\frac{-t}{\tau_{rise}}})(P_1 e^{\frac{-t}{\tau_{\text{decay}}}} + P_2) \qquad (2)$$

i.e. an exponential rise resulting in the build-up of two components, $P_1$ and $P_2$, the first one decaying with $\tau_{\text{decay}}$, the second one being a constant. Assuming $P_2$ to be constant within the 1 ps window analyzed here is justified because P has not decayed even at 30 ps, as evident from a scan with longer delays shown in section 5 of the Supplementary Information. As in the case of the hot electrons in section 2.1, the population model is convolved with the laser pulses‘ cross correlation $f(t)$ prior to fitting. In order to reduce the uncertainty, we perform a fit procedure, in which $f(t)$ is globally optimized for the hot electron signal and the P signal. The hot electron signal is integrated from 0.1 to 0.3 eV above $E_{\text{F}}$. Data and fit are comparable to those shown in **Figure *2*b** and are shown in section 6 of the Supplementary Information. The respective fit for P is shown as a solid line in **Figure 6a**. The fit reproduces the transient; residuals are shown in the Supplementary Information. We obtain $\tau_{\text{rise}}$ is 17±7 fs, which is close to the calculated polaron formation time of 25 fs in the $TiO_2(110)$ subsurface.[42] The cross correlation FWHM is 65±8 fs and in agreement with fitting the hot electron transients separately. Confidence intervals ($1\sigma$) were determined from the $\chi^2$ surface by varying one parameter while re-optimizing the others (F-test criterion). The error bars of $\tau_{\text{rise}}$ account for the correlation with the cross correlation width and time zero. The decay time of the exponential is $\tau_{\text{decay}}$= 465 fs, albeit with an error bar > 50 %. $\tau_{\text{decay}}$ is tentatively attributed to the decay of the nascent polaron population before complete stabilization, whereas the main part of the polaron population exhibits a lifetime exceeding 30 ps.

Finally, we turn to the energy stabilization (prediction iv). Clearly, former CB electrons in a state that lies 0.3 eV below $E_{\text{F}}$ have already stabilized significantly within the ultrafast formation time of 17 fs. We further inspect the photoelectron spectra as a function of pump-probe delay. Two exemplary spectra, for 35 fs and 215 fs, are shown in **Figure b**. Clearly, P is shifted toward lower energy at the larger pump-probe delay. To quantify the changes of the spectra as a function of pump-probe delay, we fit the spectra with a Gaussian function (red lines in **Figure b**). The retrieved peak positions are shown in **Figure c**. The state shifts from -0.243 to -0.295 eV in the first 300 fs. To determine the stabilization time constant, we fit the delay-dependent peak positions with a single exponential decay function (red solid line in **Figure 6c**). It describes the trend well and results in a stabilization time constant of $\tau_{stabil} = 133 \pm 16$ fs. This shows that P exhibits further energy stabilization in addition to the 0.3 eV during the formation of the polaron with $\tau_{rise} = 17 \pm 7$ fs. An energy stabilization with several steps due to different phonon modes is commonly observed upon polaron formation and its analogue of solvation in polar solvents[75,76].

We note that, based on fluorescence signals at low emission energies[69], self-trapped excitons are discussed as an alternative to individually trapped of electron (or hole) polarons. However, recent theoretical calculations suggest that electrons and holes in rutile $TiO_2$ rather form individual polarons[36]. Experimentally, we cannot exclude that the electrons observed in the P state are still bound to holes via the Coulomb interaction, although the Coulomb interaction itself would not be expected to contribute significantly to the binding energy of P as discussed above. Notably, the quantitative results of our study, i.e. formation time, binding energy and including the predicted subsurface localization, are in agreement with theory predicting electron polaron formation as individual entity[36,42].

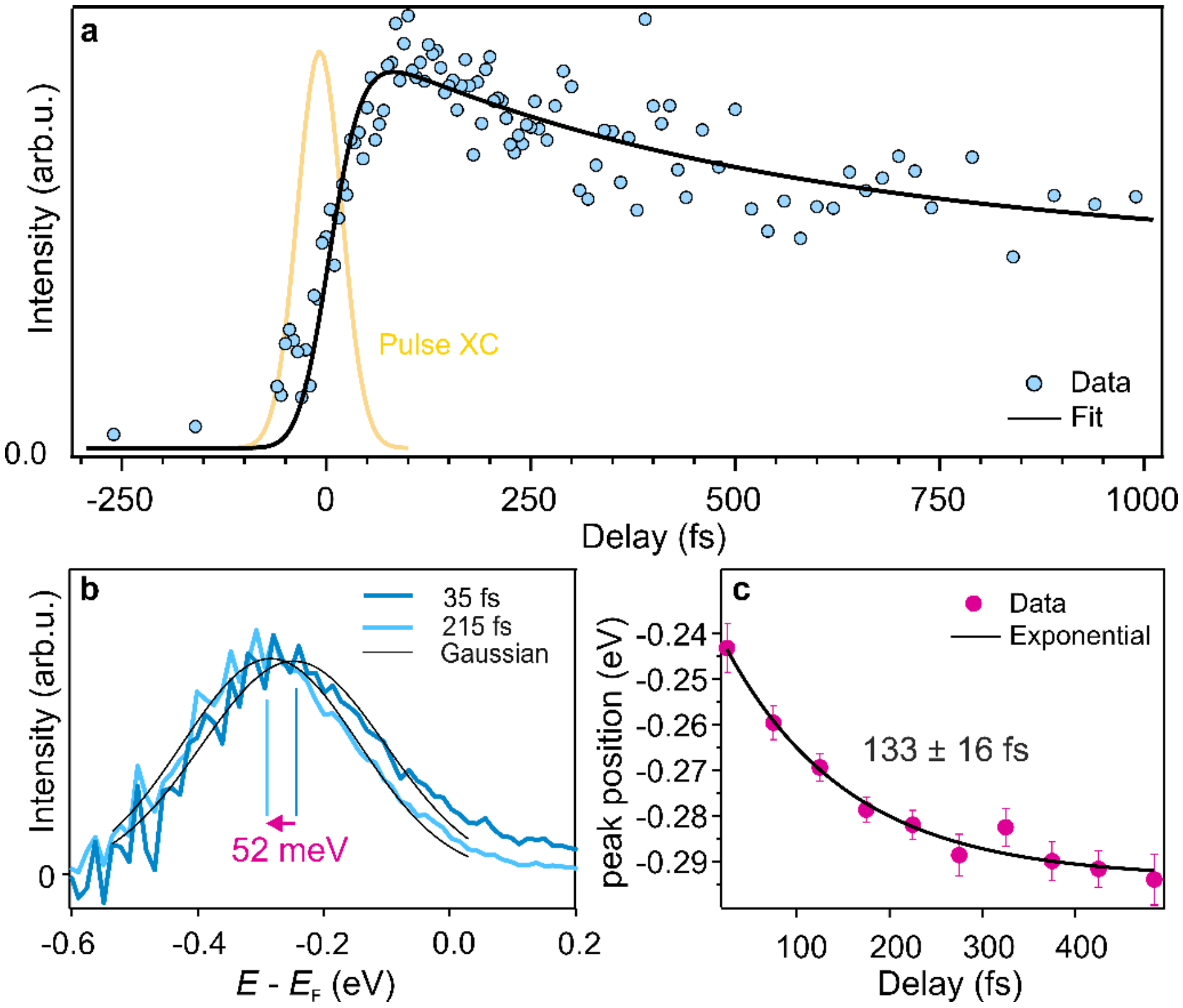

**Figure 6** Evaluation of the dynamics of the pump-induced state below $E_F$ (a) Integrated intensity of the energy range as a function of pump-probe delay, averaged between -0.6 – 0 eV and fit using the population model in equation (2). (b) Pump induced photoelectron intensity averaged between 10-60 fs (black curve noted by 35 fs) and 190-240 fs (blue curve noted by 215 fs) together with Gaussian fits. (c) Change of the peak position, as a function of pump-probe delay, together with a single exponential fit.

## 3. Conclusion

We investigated the electron dynamics in rutile $TiO_2(110)$ upon photoexcitation across the direct band gap and can now draw a conclusive picture of the intrinsic electron relaxation pathways. Two types of electrons are identified: Hot electrons that scatter to the CB minimum on a timescale of 40-80 fs, and electron polarons with a measured binding energy of 0.3 eV with respect to $E_F$. As the CB must be above $E_F$ (even if it is close to it), this represents the lower limit of their vertical ionization energy $E_{vert}$. The high binding energy of photogenerated electron polarons in $TiO_2$ results mainly from one fast stabilization step taking place with only 17 fs, close to the theoretical prediction of 25 fs. Stabilization continues and within 133 fs resulting in a long-lived species. The lifetime exceeds 30 ps, which is in agreement with previous measurements that show that the recombination of photoexcited carriers in single crystal $TiO_2$ samples happens on a ps to ns time scale[17–19]. All of these electron polaron properties are not only in agreement with theoretical predictions, but also match with previous stationary experimental results: IR spectroscopy of photoexcited $TiO_2$ reported polaron energies of 0.3 eV[46,50,51]. Furthermore, we find that electron polarons stabilize underneath the space charge layer, which is also in agreement with stationary experiments: Although not identified as polaron trapping, electron paramagnetic resonance measurements in nanoparticles show that above band gap photoexcited electrons are trapped in the bulk of rutile $TiO_2$[77]. The present time-resolved experiments therefore align with previous work, but provide a crucial new perspective: (i) The electron polarons represent the majority of the photoexcited electrons at the Brillouin zone center, which are those that are available for efficient interfacial electron transfer. (ii) Polaron formation happens on very early femtosecond timescales, i.e. before diffusion and interfacial charge transfer take place[21].

Conventionally, the energy of photoexcited electrons, and hence their driving force for redox reactions and charge separation, is inferred from stationary band-edge measurements[3–6]. For the majority of electrons, however, this picture fails as they self-trap as polarons. As discussed in the introduction, polaron formation both lowers the driving force for electron transfer, but also converts a barrier-free transfer of a delocalized band-edge electron into a thermally activated one. The polaron state appears at a binding energy of 0.3 eV *below* $E_\mathrm{F}$. Finding unoccupied electron-accepting states for electron transfer is therefore extremely unlikely. The subsurface localization further lowers the probability of electron transfer to adjacent materials. Both findings are crucial for applications. Bulk carriers should contribute considerably less to interfacial photocurrents than previously assumed[6] and contribute less to surface photocatalysis. Indeed, a reduced bulk-carrier contribution has been noted for rutile relative to anatase[11] although that study did not distinguish electrons from holes, whereas our measurements isolate the electron contribution.

Although free carriers are also present, they form a minority of the photoexcited electrons and can therefore likely not explain the great success of rutile $TiO_2$ in many photocatalysis applications or the synergistic effects reached by combining rutile with other materials. The frequently-drawn diagrams[2,78] showing photoexcited electrons and holes in the bulk of $TiO_2$ nanoparticles migrating to the surface and driving photochemistry are inconsistent with our findings. We speculate that optical excitation at interfaces plays a significant role in photocatalytic activity of $TiO_2$-based systems, as already recognized by several experimental[14,77,79,80] and theoretical works[81,82]. The interfacial electronic structure indeed can be strongly hybridized[3], allowing for new optical transitions that may become dominant due to the large surface to volume ratio in nanoparticles[77]. Furthermore, ultrafast interfacial trapping[7], provided that the timescale competes with that of polaron formation, might promote more electrons to the surface where they can be used for photocatalysis, and reduce the relative number of electrons trapped as polarons in the bulk. The here resolved electron dynamics enable developing a more realistic understanding of the performance of rutile $TiO_2$-based applications and optimizing them. They also provide a basis for interpretation of time-resolved data measured with various methods in more complex sample environments.

## Experimental Section

*Photoelectron spectroscopy*: Photoelectron spectroscopy measurements are conducted in an UHV chamber ($p<10^{-10}$mbar) using a hemispherical electron energy analyzer (PHOIBOS 100, Specs GmbH). As photon source, we use laser pulses generated by a table top laser system as described below. The hemispherical analyzer measures the intensity distribution of the photoemitted electrons as a function of their kinetic energy. The kinetic energy $E_{\mathrm{kin}}$ is related to the binding energy $E_{\mathrm{B}}$ of electrons within the sample via energy conservation $E_{\mathrm{B}}=\mathrm{h}\nu-\Phi-E_{\mathrm{kin}}$, where $\Phi$ is the work function. The work function is determined from the spectral position of the low-energy cut-off $E_{\mathrm{S}}$ and the Fermi cut-off $E_{\mathrm{F}}$ (arising from electrons with $E_{\mathrm{B}}=0$) via $\Phi=\mathrm{h}\nu-(E_{\mathrm{F}}-E_{\mathrm{S}})$. The spectral position of $E_{\mathrm{F}}$ is obtained from measuring the Fermi edge at the gold sample holder, which is in electrical contact with the sample surface. In order to correctly determine $E_{\mathrm{S}}$, a bias voltage of 1.5 eV is applied between analyzer and sample. This ensures that photoemitted electrons such as secondary electrons with zero kinetic energy can be detected[83]. All measurements are performed at 100 K. For all shown spectra, the electron energies are given as $E-E_{\mathrm{F}}=-E_{\mathrm{B}}$, i.e. as their initial state energies within the sample. The energy resolution of the photoemission setup is about 80 meV. For the here presented measurements, electron emission is monitored at normal emission. The range of angles recorded corresponds to $\pm 0.1$ $Å^{-1}$ around the $\Gamma$ point of the $TiO_2$ Brillouin zone.

For time-resolved measurements, two laser pulses with different photon energies are spatially and temporally overlapped at the sample. The pump laser pulse photoexcites the sample and, after an adjustable time delay, the probe laser arrives and measures the electron energies of the photoexcited sample. Pump und probe laser pulses are p-polarized and are incident at 45° at the sample. The time delay is adjusted with variation of the optical path length of the pump laser pulse using a delay stage. The laser pulses for pump-probe spectroscopy are generated from a regenerative amplifier system running at 200 kHz (PHAROS, Light Conversion) and several nonlinear optical parametric amplifiers (I-OPA and Orpheus-N-3H, Light Conversion). The I-OPA emits laser pulses with 1.55 eV photon energy, which are quadrupled to 6.2 eV for the probe laser pulse with about 60 fs duration. The Orpheus-N-3H delivers the pump laser pulses with photon energies varying from 3.6 eV to 4.1 eV and about 25 fs duration.

To show the comparably weak pump-induced dynamics, the photoelectron intensity at small negative pump-probe delays (-200 to -2000 fs) is subtracted from the time-dependent data sets. A comparison of the pump-induced signal and the background is shown in section 1 of the Supplemental Information.

*Sample preparation:* The rutile $TiO_2(110)$ single crystal (Princeton Scientific corp.) is prepared in situ by repeated cycles of $Ar^+$-sputtering (0.75 keV, 10 µA, 10 mins) and annealing ($T_{\text{max}}$= 900 K, at 30 K/min) in a preparation chamber ($p=2\times10^{-10}$ mbar). The surface reconstruction is checked via low energy electron diffraction (LEED). The preparation procedure leads to a partly reduced sample due to missing oxygen atoms in the bulk and surface region created upon annealing in UHV[1]. This induces n-type doping[1] and an occupied band gap state at 0.6-0.7 eV below the Fermi energy (section 1 of the Supplemental Information). An imbalance between surface and bulk/subsurface oxygen vacancies leads to band bending[84]. To test the influence of the surface conditions - in particular band bending - in the experiment, we control the amount of surface oxygen vacancies by introducing an annealing step under oxygen atmosphere in the preparation cycles. The sample is exposed to $O_2$ ($3\times10^{-6}$ mbar) at 300 K for different durations after the sputtering step and before annealing. The work function of the sample decreases from 5.1 eV ($S_{low}$ with annealing time of 10 minutes in oxygen) to 4.9 eV ($S_{high}$, without oxygen annealing). These values are in agreement with previous with previous approaches to control the surface oxygen concentration and indicate different magnitudes of surface band bending[85]. Surface band bending is investigated with monitoring surface photovoltage on long delay times (section 2 of the Supplemental Information). Sample $S_{low}$ exhibits almost flat band conditions, and sample $S_{high}$ exhibits downward surface band bending.

*Note on AI usage:* For part of the text of this manuscript ChatGPT and Claude have been used to optimize the wording. The content of the paper exclusively originates from the authors.

**Acknowledgements**: We thank Dr. Samuel Palato for performing the fit shown in Fig. 6a and computing the F-test. We acknowledge Prof. Hrvoje Petek for insightful discussions.

## Data Availability Statement

All data analyzed during the current study are available upon reasonable request from the corresponding author.

## Conflicts of Interest

The authors declare no conflicts of interest.

## Supporting Information

Supporting Information is available for this article.

**Supplementary Information**

# Ultrafast polaron formation efficiently traps electrons beneath the rutile $TiO_2(110)$ surface

*Xiang Zhang, Lukas Gierster*, and Julia Stähler*

Humboldt-Universität zu Berlin, Institut für Chemie, 12489, Berlin, Germany

Email: lukas.gierster@hu-berlin.de

## 1. Stationary signal

To characterize the sample surface we performed stationary photoelectron spectroscopy to check the work function and the occupied electronic states. Due to defects such as oxygen vacancies introduced upon the sputtering/annealing cycles used for sample preparation (cf. experimental section in the main manuscript), a band gap state (BGS) just below the Fermi level is expected. The stationary spectrum of the dataset discussed in Figure 2 of the main manuscript is shown in **Figure S1**. It exhibits two peaks at -1.0 eV and about -0.6 eV with respect to the Fermi energy $E_F$, which are attributed to secondary electrons and the BGS, respectively. To determine the work function of the sample and the energy of the BGS we model the photoelectron distribution $I(E)$ with

$$I(E) = \left( I_{sec} * e^{\frac{-(E-E_s)}{w_s}} + I_{BGS} * e^{-\left(\frac{(E-E_{BGS})}{w_{BGS}}\right)^2} \right) * H(E - E_s) \tag{S1}$$

which is the sum of the secondary electron contribution and a Gaussian peak accounting for the BGS. The secondary electron distribution is modelled with an exponential decay. $H$ is the heavyside function, which is introduced as only electrons with final state energy higher than the vacuum level can leave the sample. This terminates the photoelectron distribution at the secondary electron cut-off $E_S$. $I(E)$ is finally convolved with the instrument response function (a Gaussian function with 80 meV FWHM) and fitted to the experimental measured spectrum. The fit shown in **Figure S1** reproduces the data satisfactorily. The BGS results to be at -0.63 eV with respect to $E_F$, in agreement with previous reports[1,2]. The work function is determined from the position of the low-energy cut-off $E_S$ and the Fermi cut-off $E_F$ (determined from the gold sample holder as described in the experimental section) via $\Phi = h\nu - (E_F - E_S)$. It is 4.9 eV for this sample surface. Note that work function and BGS position vary with surface conditions. In the following we discuss work function and band bending of two differently prepared surfaces.

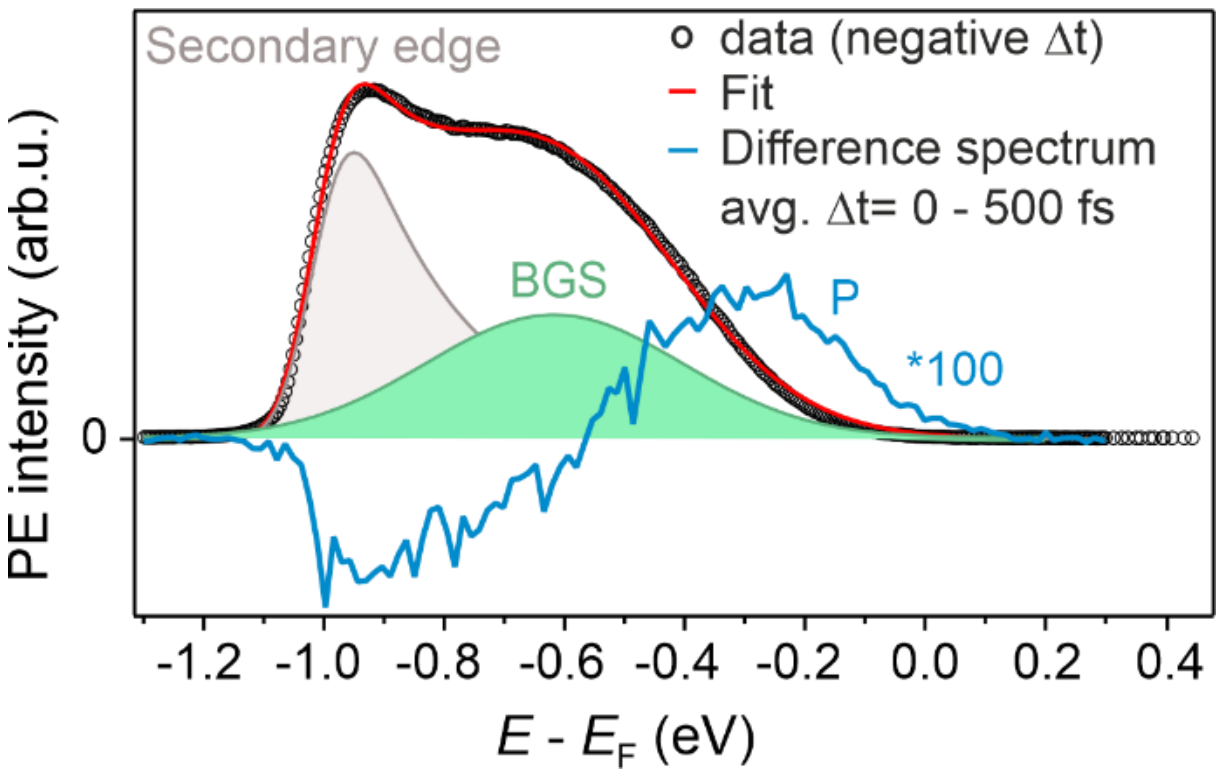

***Figure S1*** *Photoelectron spectrum at negative pump-probe delays, recorded with $h\nu_{Probe}$ = 6.2 eV, $h\nu_{Pump}$ = 4.1 eV (markers). The red curve is a fit curve according to equation (S1). The grey and green filled area denote the contributions from secondary edge and bandgap state (BGS). For comparison, the figure also shows the difference spectrum of positive with respect to small negative delays discussed in the manuscript (polaron signal P, blue line).*

## 2. Characterization of band bending

The introduction of donor or acceptor-type defects at the surface is expected to change the surface potential, which go along with a change of the work function and surface band bending. To test whether P is a surface state, we test in the main manuscript in section 2.3 the dependence on the surface potential. We control the amount of surface oxygen vacancies by introducing an annealing step under oxygen atmosphere in the preparation cycles. As described in the experimental section, a sample surface with relatively high defect density $S_{high}$ (work function 4.9 eV) is produced and a sample surface with lower defect density $S_{low}$ (work function 5.1 eV). The work function already indicates a change of the surface potential, which should also be reflected in a change of band bending.

Band bending can be probed with time-resolved photoelectron spectroscopy by monitoring the position of the band edges or gap states pinned to these bands as a function of pump-probe delay[3]. Upon photoexcitation in the space charge region, surface band bending drives the spatial separation of electrons and holes produced by photoexcitation. This leads lead to a transient flattening of the equilibrium surface band bending (cf. the sketch in **Fig. 1c** in the main manuscript). Surface photovoltage shifts are very common and have been also observed for $TiO_2(110)$[4]. Here we use the BGS as a measure of surface photovoltage shifts. It is located in the surface and subsurface region of the $TiO_2$[5] and, therefore, is affected by the change of the surface potential like the band edges.

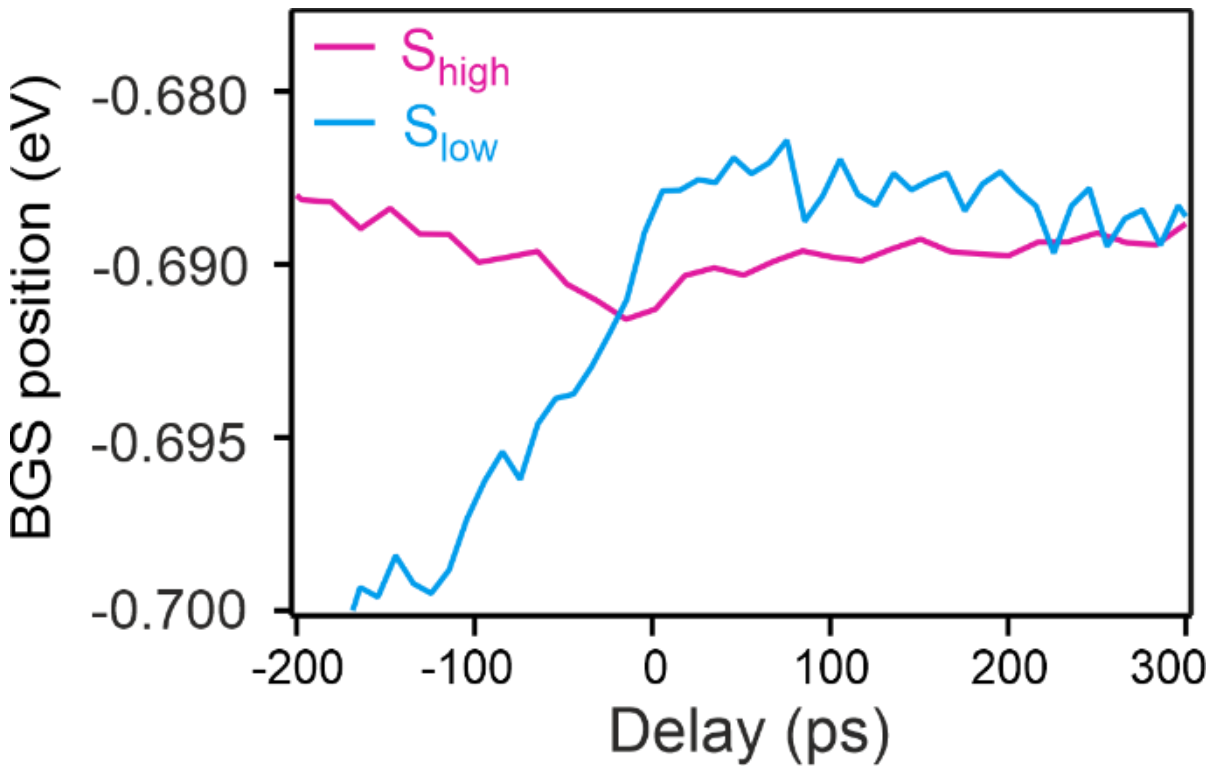

***Figure S2*** *Surface photovoltage shift. The energetic position of the BGS for two differently prepared sample surfaces ($S_{high}$, $S_{low}$, see text). $S_{low}$ shows a transient shift over a time scale of tens of picoseconds due to downward band bending and surface photovoltage. For $S_{high}$ the absence or apparent inversion of the shift direction indicates flat bands or slight upward surface band bending. The BGS positions for $S_{high}$ are vertically offset by 0.05 eV for clarity.*

The position of the BGS, determined with the fitting described in the preceeding section, is shown as a function of pump-probe delay in **Figure S2**. We first discuss $S_{high}$ and then $S_{low}$. For $S_{high}$, at a large negative delay of -200 ps, the BGS is at an energy of -0.7 eV. The position of the BGS monotonously increases towards time zero. For pump-probe delays larger than zero, it monotonously decreases again slowly on a hundreds of ps timescale. Both dynamics in the negative and positive delay are attributed to the surface photovoltage effect albeit in different ways. The reason is that the pump-induced change of the surface potential affects both, electrons outside (negative delays) and inside the sample (positive delays). The negative delay dynamics probe a change of the potential *in front* of the sample surface and have been characterized for example for GaAs[6], Silicon[7] and ZnO[8]. Briefly, at negative delays, photoelectrons are emitted by the probe laser pulse from the sample *before* the pump laser pulse arrives. The electron cloud is still in the vicinity of the sample surface when the pump-induced potential changes affect their energies (i.e. accelerates or slows them down) on their flight through the vacuum to the detector. At positive delays, the electrons are only photoemitted *after* the arrival of the pump laser pulse. Towards this direction, the observed energy shift corresponds to the surface photovoltage-induced potential within the sample, and the dynamics reflect the actual temporal evolution[6]. In our case, the direction of the pump-induced shift is upwards in energy, both towards negative and positive pump-probe delays. The upward shift shows that the sample must exhibit downward surface band bending in equilibrium (i.e. without photoexcitation) due to the surface photovoltage effect. For an upward surface band bending, the surface photovoltage effect would always lead to a downward shift towards larger pump probe delays, which is not observed.

We now inspect the less reduced surface $S_{low}$. Due to its higher work function we expect that the bands are more upwards bent, i.e. we expect less downward surface band bending and therefore a weaker surface photovoltage shift. As shown in **Figure S2**, contrary to $S_{high}$, the BGS for $S_{low}$ shows no upward shift from negative delays towards time zero. Instead, on careful inspection a small (few meV) downward shift can be discerned. At positive pump-probe delays the shift relaxes. The pump-induced downward shift is opposite to the upward shift observed for $S_{high}$. It could indicate slight *upward* surface band bending. However, the observed shifts are very small and at the limit of what we expect to be resolvable with our analysis. The clear differences in the dynamics, however, enable the conclusion that, in contrast to $S_{high}$, the low defect surface $S_{low}$ shows a strongly reduced photovoltage effect. This suggests the absence of equilibrium downward band bending. This matches the expectation from the higher work function of this sample surface.

The above shows that $S_{high}$ and $S_{low}$ exhibit significantly different surface potentials, leading to different work functions and the presence of downward band bending in $S_{high}$, and the absence of the latter in $S_{low}$. We emphasize that the surface photovoltage-induced shift of the equilibrium band structure presented above leads to changes in the spectra exclusively on a timescale of hundreds of picoseconds and that there is no abrupt change at time zero. This is reasonable considering that a laser with comparably low photon energies is used here[6,9]. If higher photon energies are used[4], leading to higher kinetic energies of electrons on their trajectory to the detector, the negative delay dynamics would change and the change at time zero eventually would become abrupt[9].

## 3. Extended spectra comparing P and N

We recorded time-resolved spectroscopy data of the TiO2 under several surface conditions, pump power and pump photon energy as shown in the main manuscript in section 2. As described in section 2.1, besides the positive signal P, a negative signal N is observed. Throughout the manuscript, in Figures 2, 4 und 5 it is already clear that the signal P and N are not correlated, because the intensity of N changes with respect to P: In Fig. 2c, for example, P and N are of similar magnitude, but not so for the datasets shown in Fig. 4, when comparing the surfaces $S_{low}$ and $S_{high}$. In **Figure S3** a few more datasets from different experimental runs on different surfaces are shown, which all exhibit different magnitudes of signal N and approximately the same magnitude of signal P. It should be noted that these spectra are not normalized. The almost identical amplitude and peak position of P for different work functions supports the statement in the main manuscript that P is independent on the surface conditions and must therefore be originating from the subsurface or bulk of $TiO_2$.

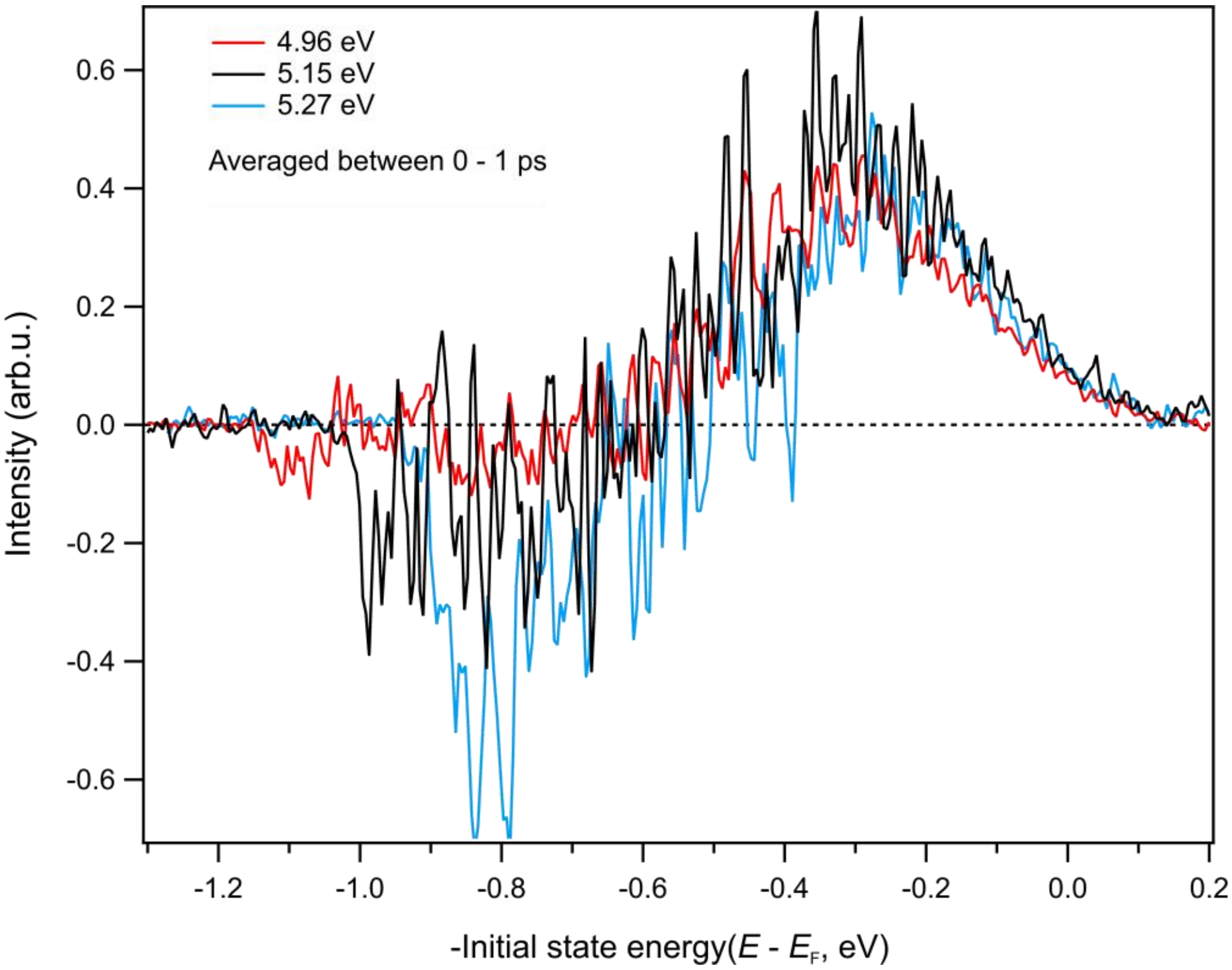

***Figure S3*** Difference spectra (negative delay subtracted) measured for different samples with different work functions as indicated in the figure legend ($h\nu_{Probe}$ = 6.2 eV, $h\nu_{Pump}$ = 4.1 eV). The positive signal P is virtually unchanged, while the signal N varies.

## 4. Comparison of the relative magnitude of the polaron signal P and the hot electron signal

The measured photoelectron intensity depends on both the population of the initial state and the corresponding photoemission matrix element, including the photoemission cross section. The actual cross sections of the P and hot-electron states cannot be determined independently in the present experiment. However, since both signals are measured with the same probe photon energy of 6.2 eV and their initial state energy is close, we approximate, as commonly done, their relative photoemission matrix elements as comparable. Under this assumption, their integrated photoelectron intensities provide an estimate of their relative populations.

For the data in Fig. 1a of the main manuscript, the summed-up PE intensity of P from -0.6 eV to 0 eV, and the hot-electron signal from 0 to 0.6 eV is shown in Figure S4. They have a different temporal evolution (evaluation see main manuscript). At their respective maxima in the temporal evolution the signal is $N_P$=61 and $N_{hot}$ =8 counts, respectively. This is used to estimate the fraction of photoexcited electrons forming the P state and those being present as conduction band electron in the main manuscript.

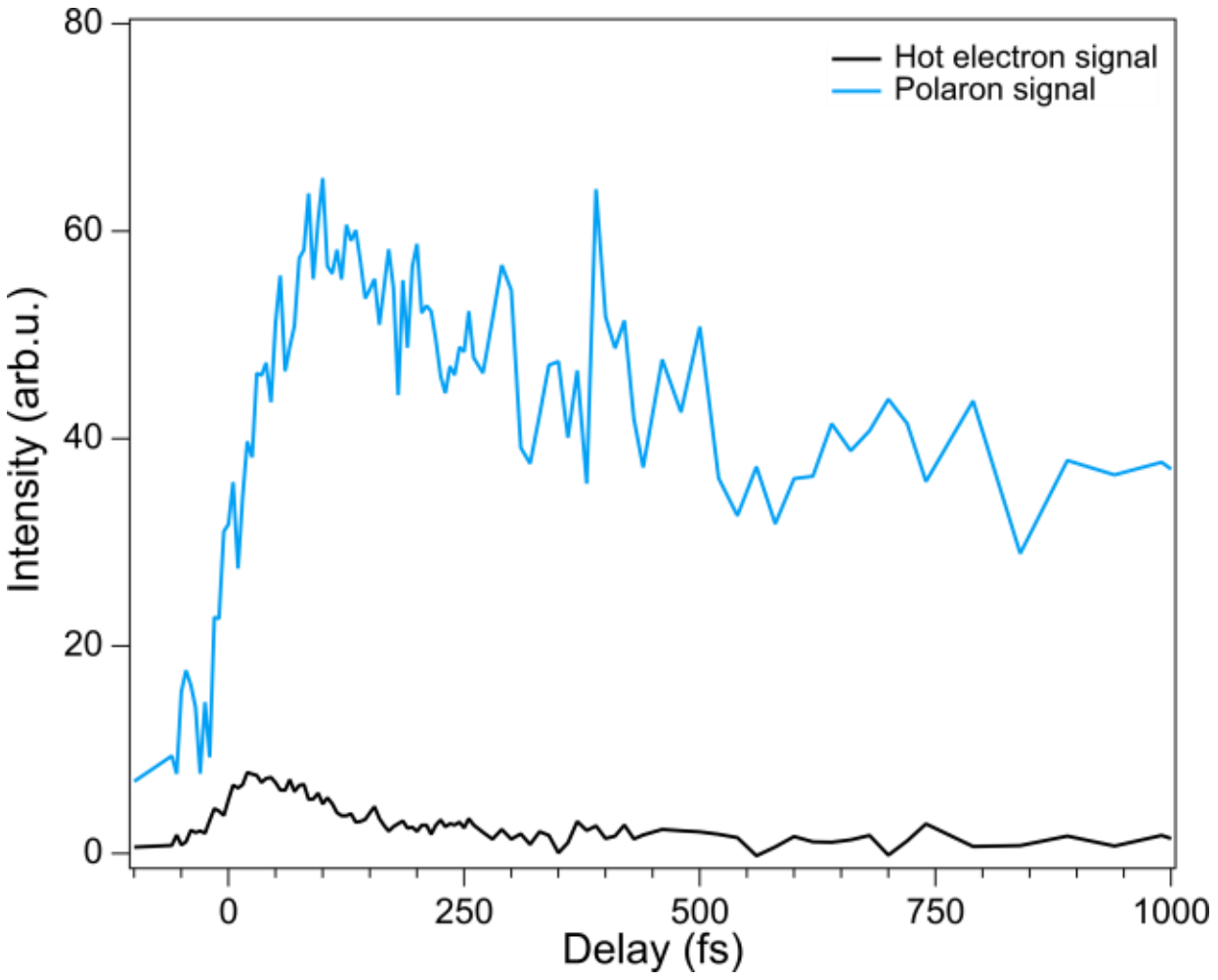

***Figure S4*** Summed-up photoelectron intensity at different energy ranges, extracted from the dataset shown in Figure 2a of the main manuscript. For the energy ranges of the polaron signal (signal P) and the hot-electron signal, please see the text.

## 5. Polaron signal P at longer delays

In the main manuscript we focus on the electron relaxation dynamics in the first picosecond. **Figure S5** shows the 2D plot of a dataset recorded with an extended delay range compared to the data presented in the manuscript. This shows that the polaron has a lifetime exceeding 30 ps.

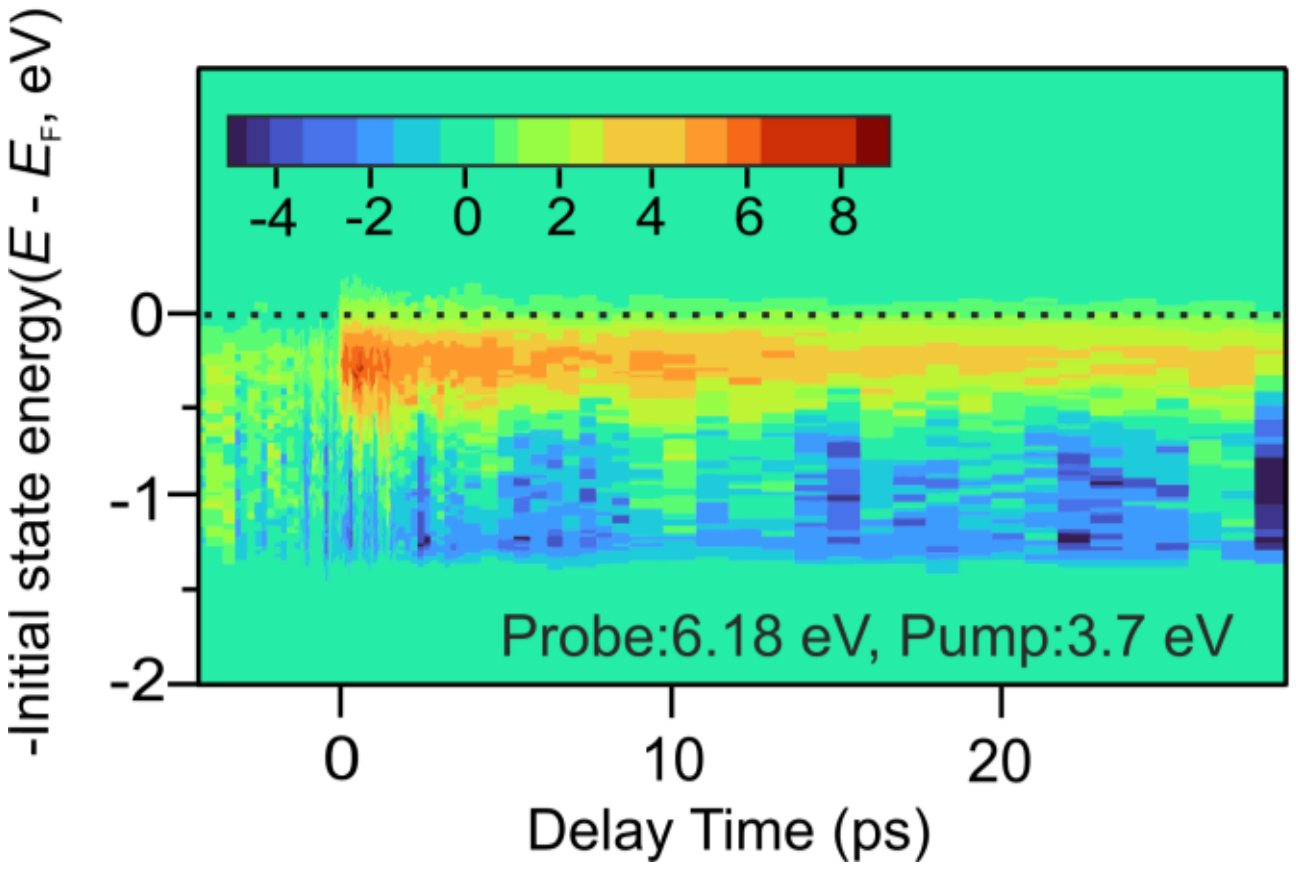

***Figure S5*** Negative delay background-subtracted time-resolved photoemission signal up to 30 ps.

## 6. Additional fitting details for determination of the Polaron signal rise time

As described in the main manuscript, the rise time of the polaron signal is determined from a global fit to the hot electron transient above $E_F$ and the P signal below $E_F$. The hot electron signal is taken from integration from 0.1 to 0.3 eV with respect to $E_F$ to capture dynamics as short as possible and to avoid any possible overlap with the polaron signal taken from -0.6 to 0 eV. The fitting is described in the main manuscript. The hot electron signal serves as a reference for the instrument response function to enable the extraction of the short rise time of the polaron signal. In the main manuscript we only show the polaron signal and the fit in the interest of space. **Figure S6a** and **b** shows the two signals together with the fits. The residuals are shown in **Figure S6c** and **d**. This shows that the fit reproduces the data satisfactorily

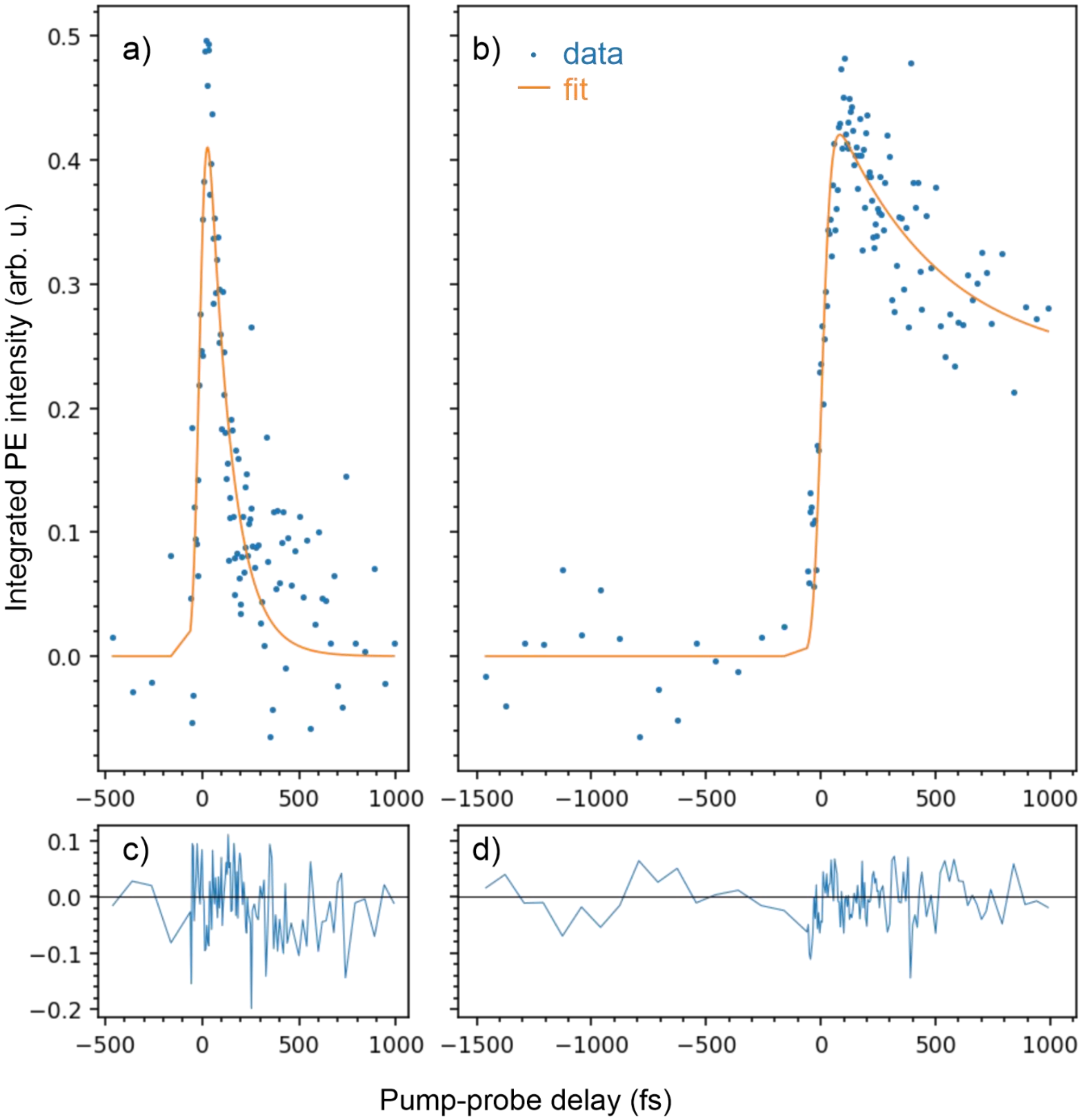

***Figure S6** a) and b): Intensity transients of the hot electrons and polaron signal (dots) and fits (orange lines). c) and d): Residuals*